\documentclass[letterpaper,10pt,conference]{ieeeconf}
\IEEEoverridecommandlockouts
\usepackage[style=ieee]{biblatex}
\usepackage{amsmath,amssymb,amsfonts}
\usepackage{algorithmic}
\usepackage{graphicx}
\usepackage{textcomp}
\usepackage{xcolor}
\usepackage{float}
\def\BibTeX{{\rm B\kern-.05em{\sc i\kern-.025em b}\kern-.08em
    T\kern-.1667em\lower.7ex\hbox{E}\kern-.125emX}}
\title{Neural ODE-Based Economic Model Predictive Control for Greenhouse Climate Optimization}

\author{SOUMO Emmanuel Arnaud and Athanasios Polydoros%
\thanks{Both authors are with the School of Engineering and Physical Sciences, University of Lincoln, Lincoln, UK.
{\tt\small esoumo@lincoln.ac.uk, apolydoros@lincoln.ac.uk}}%
}

\begin{document}
\maketitle

\begin{abstract}
Economic nonlinear model predictive control (NMPC) of greenhouse climate relies on a coupled climate--crop prediction model. In this simulation study, the physics-based model in the NMPC was replaced by a neural ordinary differential equation (neural ODE) trained on data from a benchmark lettuce greenhouse model, and a latent neural ODE forecasts the weather from past observations. The constraint back-offs of the controller were tuned offline by backpropagating the closed-loop cost through the differentiable controller. Four configurations were compared: neural-ODE and exact-model NMPC, each with and without tuned back-offs. They were tested on four staggered 40-day weather periods not used for training, with three weather forecasts and measurement noise up to eight times the standard sensor noise. Without noise, the neural-ODE NMPC reached an economic profit indicator (EPI) comparable to that of the exact-model NMPC, but its weighted objective was 37--74\,\% higher, mainly because of humidity constraint violations; tuning the back-offs reduced this objective by 11--15\,\%. Under standard sensor noise, the objective of the tuned neural-ODE NMPC increased by only 2--4\,\% above its noise-free value, against 10--15\,\% for the tuned exact-model NMPC. The tuned exact-model NMPC nevertheless kept the lower objective at every noise level and with every forecast. The learned weather forecast recovered 68--84\,\% of the objective increase that persistence forecasting causes relative to a perfect forecast. These results indicate that a neural-ODE surrogate with tuned back-offs preserves the economic return of the exact-model NMPC and degrades less under measurement noise, but that its humidity prediction error still limits constraint satisfaction.
\end{abstract}

\section{Introduction}
\label{sec:intro}
Meeting global food demand is increasingly constrained by limited arable land, freshwater scarcity \cite{marcelis2019achieving}, and a world population expected to reach 9.7~billion by 2050 \cite{nations2019department}. Controlled-environment horticulture mitigates these constraints by achieving higher crop yields and lower specific water consumption than open-field production \cite{stanghellini2013horticultural}. However, operational costs remain high, with climate control accounting for 70\%--85\% of expenditure in northern latitudes and up to 50\% in milder regions \cite{iddio2020energy, engler2021review}. This energy burden, coupled with a growing shortage of experienced greenhouse operators \cite{christiaensen2020agriculture, hemming2019remote}, creates a strong economic imperative for autonomous climate control systems.

Greenhouse climate regulation operates as an economic control problem. Traditional rule-based controllers often fail to capture maximum crop revenue \cite{van2010optimal}, whereas optimal control directly balances harvested crop value against heating, ventilation, and CO$_2$ dosing costs within prescribed climate bounds \cite{van2020optimal}. Model predictive control (MPC) addresses weather uncertainty by re-optimizing inputs over a receding horizon \cite{kuijpers2022weather}, but its performance depends heavily on the accuracy of an underlying prediction model---typically a coupled climate--crop model \cite{tap2000economics,katzin2022process}. As these mechanistic models become more detailed, their online optimisation becomes computationally expensive \cite{katzin2022process}, and adapting them to new facilities or cultivars requires specialised calibration experiments \cite{seginer1997nitrate, talbot2024development}. Replacing a complex source model with a compact, learned surrogate decouples real-time optimisation overhead from system detail while enabling straightforward re-identification from operational measurements \cite{mokhtar2022using}.

Machine learning has been incorporated into greenhouse climate control through two main paradigms. In hybrid approaches, learning augments the control policy while retaining an explicit model of the system dynamics; for example, reinforcement-learning (RL) policies have been used to shape terminal costs and constraints within MPC \cite{msaad2025rl} or to coordinate LSTM-based building controllers \cite{hajialigol2025hierarchical}. Alternatively, machine learning can replace the predictive model itself. \cite{arnaud2025data} integrated bidirectional LSTM and GRU networks into a predictive controller for greenhouse lettuce production, improving humidity regulation and achieving up to 40\% faster execution with the GRU-based model than with its LSTM counterpart. However, recurrent predictors such as these introduce distinct numerical challenges in gradient-based economic NMPC. Window-based predictors require past states, inputs, and disturbances to be tracked within the optimisation problem, increasing derivative-evaluation costs over the historical window. In contrast, a neural ODE represents the system dynamics as a continuous-time vector field, $\dot{x} = f_\theta(x,u,d)$, and preserves the Markov property in the state space. It can therefore be incorporated directly into multiple-shooting nonlinear programs through continuity constraints, in the same manner as a mechanistic model, without requiring history windows during gradient computations. \cite{boersma2024bayesian} proposed a sparse Bayesian neural ODE to model lettuce growth and indoor climate over three-day horizons, yielding 99\% prediction-confidence intervals. However, this model was evaluated under known weather conditions and initial states and was not integrated into a closed-loop control framework.

Despite these advances, three research gaps remain. First, it is unclear how much economic performance a learned surrogate retains when it replaces a mechanistic model in economic NMPC solved with exact-Hessian interior-point methods. Second, a deployed controller never sees the true weather or the true state; it plans with imperfect weather forecasts and acts on noisy sensor measurements. Simulation studies usually assume perfect future weather and noise-free state feedback; therefore, it is not known how the loss caused by a surrogate model compares with the losses caused by forecast errors and measurement noise, or whether a surrogate-based controller degrades faster or slower than an exact-model controller as the sensors become less accurate. Third, model--plant mismatch and measurement noise both mean that constraints satisfied along the predicted trajectory may still be violated in the greenhouse. Tightening the constraints (back-offs) can prevent such violations; however, the best back-offs depend on the model error and closed-loop behaviour, and finding them by trial and error in a physical greenhouse is economically impractical.

This simulation study addresses these gaps against a known ground truth: the Van Henten model serves as both the data source and virtual plant; therefore, the losses caused by the surrogate, weather forecast, and measurement noise can be isolated and measured accurately. The main contributions are as follows:
\begin{itemize}
  \item A neural ODE surrogate of the coupled climate--lettuce dynamics, trained through one explicit fourth-order Runge--Kutta (RK4) step and embedded in an economic NMPC solved with IPOPT and exact Hessians;
  \item A latent neural ODE forecaster that predicts the four weather disturbances from past on-site measurements only, giving a fully causal forecast;
  \item An offline, differentiable closed-loop tuning of the constraint back-offs (NeuralODE-Hunt), adapted from \cite{cummins2024deepc}, which compensates for model--plant mismatch without experiments on a physical greenhouse and is applied to both the neural-ODE and the exact-model NMPC;
  \item A systematic evaluation of four controller configurations (neural-ODE and exact-model NMPC, each with and without tuned back-offs) over four held-out 40-day growing periods, under perfect, learned, and persistence weather forecasts and under measurement noise of up to eight times the nominal sensor noise, which separates the economic losses due to model mismatch, forecast errors, and sensor noise and shows how each controller degrades as sensing becomes less accurate.
\end{itemize}
\section{Greenhouse System and Control Problem}
\label{sec:system}

\subsection{Greenhouse--crop dynamics}
\label{subsec:dynamics}

The plant is the lettuce greenhouse of \cite{van1994greenhouse}. This physics-based model
couples crop growth (photosynthesis, respiration and transpiration) with the energy and mass
balances of the greenhouse air. Heat, CO$_2$ and water vapour are exchanged with the outside
through ventilation. It is written as
\begin{equation}
  \dot{x} = f(x,u,d,p), \qquad y = h(x,p),
  \label{eq:plant}
\end{equation}
where $p \in \mathbb{R}^{28}$ holds the parameters; $f$, $h$ and $p$ are given in
\cite{van1994greenhouse}. The system is sampled with period $T_s = 900$\,s, with zero-order
hold on $u$ and $d$. One fourth-order Runge--Kutta (RK4) step per period gives
\begin{equation}
  x_{k+1} = F(x_k,u_k,d_k), \qquad y_k = h(x_k).
  \label{eq:plant_discrete}
\end{equation}
Model~\eqref{eq:plant_discrete} serves two purposes. It is the simulated plant on which every
controller is evaluated, and it generates the data from which the surrogate of
Section~\ref{sec:node} is learned. The neural ODE-based NMPC never sees $f$. The exact-model NMPC uses $F$ directly as its
prediction model, so it represents the
ideal case of exact plant knowledge and is the reference for all comparisons.

\subsection{States, inputs, and disturbances}
\label{subsec:variables}

The model has four states, three inputs and four weather disturbances
(Table~\ref{tab:variables}). The output $y = [y_1,\dots,y_4]^\top$ expresses the state in the
units in which the climate requirements are specified: dry weight in g\,m$^{-2}$, CO$_2$ in
ppm, temperature in $^\circ$C and relative humidity in \%. The map $h$ is nonlinear, because
converting CO$_2$ and humidity to these units depends on the air temperature. The disturbances
come from weather measurements recorded during the winter of 2010--2011 \cite{kempkes2013greenhouse}. Every growing period starts from a young crop with
$x_0 = [0.0035,\ 0.001,\ 15,\ 0.008]^\top$.

\begin{table}[H]
  \centering
  \caption{Variables of the greenhouse model, with input capacities $u_{\max}$.}
  \label{tab:variables}
  \setlength{\tabcolsep}{4pt}
  \begin{tabular}{@{}llll@{}}
    \hline
    & Description & Unit & $u_{\max}$ \\
    \hline
    $x_1$ & crop dry weight            & kg\,m$^{-2}$ & \\
    $x_2$ & indoor CO$_2$ concentration & kg\,m$^{-3}$ & \\
    $x_3$ & indoor air temperature     & $^\circ$C    & \\
    $x_4$ & indoor humidity            & kg\,m$^{-3}$ & \\
    \hline
    $u_1$ & CO$_2$ supply rate & mg\,m$^{-2}$\,s$^{-1}$ & 1.2 \\
    $u_2$ & ventilation rate   & mm\,s$^{-1}$           & 7.5 \\
    $u_3$ & heating power      & W\,m$^{-2}$            & 150 \\
    \hline
    $d_1$ & solar radiation        & W\,m$^{-2}$  & \\
    $d_2$ & outdoor CO$_2$ concentration & kg\,m$^{-3}$ & \\
    $d_3$ & outdoor temperature    & $^\circ$C    & \\
    $d_4$ & outdoor humidity       & kg\,m$^{-3}$ & \\
    \hline
  \end{tabular}
\end{table}

\subsection{Economic control objective}
\label{subsec:objective}

All controllers address the same economic problem. The stage cost of period $k$ is
\begin{equation}
  \ell_k = -c_y\,(y_{1,k+1}-y_{1,k}) + c_u^\top u_k + \sum_{j=2}^{4} w_j\, v_{j,k+1},
  \label{eq:stage_cost}
\end{equation}
which rewards crop growth, charges for CO$_2$, ventilation and heating, and penalizes
violations of the climate limits. The violation of output $j$ is normalized by the width of
its admissible band:
\begin{equation}
  v_{j,k} = \frac{[\,y^{\min}_{j,k}-y_{j,k}\,]_+ + [\,y_{j,k}-y^{\max}_{j,k}\,]_+}
                 {y^{\max}_{j,k}-y^{\min}_{j,k}},
  \label{eq:violation}
\end{equation}
with $[\cdot]_+ = \max(0,\cdot)$.
The weights are $c_y = 100$, $c_u = [10,\ 1,\ 1]^\top$ and $w_j = 10^5$, so that violating a
limit always costs more than any economic gain it brings. At time $k$, given $x_k$, $u_{k-1}$
and a weather forecast $d_{k|k},\dots,d_{k+N-1|k}$ with $N = 24$ (6\,h), the controller solves
\begin{equation}
  \begin{aligned}
  \min_{u_{k|k},\dots,u_{k+N-1|k}} \quad & \sum_{i=0}^{N-1} \ell_{k+i|k} \\
  \text{s.t.} \quad & x_{k+i+1|k} = \mathcal{F}(x_{k+i|k},u_{k+i|k},d_{k+i|k}), \\
  & x_{k|k} = x_k, \quad u_{k+i|k} \text{ satisfies } \eqref{eq:input_constraints},
  \end{aligned}
  \label{eq:ocp}
\end{equation}
applies $u_{k|k}$ and repeats at $k+1$. Here $\mathcal{F}$ is the prediction model: $F$ for
the exact-model NMPC and the learned $F_\theta$ of Section~\ref{sec:node} for the neural
ODE-based NMPC. Three weather forecasts are considered: the true future weather (perfect
forecast); the learned forecaster of Section~\ref{sec:weather}; and, as the no-forecast
baseline, a persistence forecast that holds the current measurement constant over the
horizon, $d_{k+i|k} = d_k$. At night, persistence therefore also predicts night for the
whole horizon, which affects the day/night limits and CO$_2$ rules the controller plans
with. In all cases $d_{k|k}$ is the current measurement, and the plant always evolves with
the true weather. Problem~\eqref{eq:ocp} is solved by multiple shooting in CasADi/IPOPT with
exact Hessians, at most 300 iterations, and a warm start from the shifted previous
solution. The non-smooth terms of \eqref{eq:violation} are rewritten with slack variables,
which gives an equivalent smooth problem.

\subsection{Climate and actuator constraints}
\label{subsec:constraints}

\emph{Climate limits.} The bounds $y^{\min}_{j,k}$ and $y^{\max}_{j,k}$ depend on whether
period $k$ is day ($d_{1,k} \ge 10$\,W\,m$^{-2}$) or night (Table~\ref{tab:limits}). The
weather can make them impossible to meet at all times, so they are soft and enter through
\eqref{eq:violation}. The only exception is the 1600\,ppm CO$_2$ cap, which the NMPC also
imposes as a hard constraint from the second predicted state onward.

\begin{table}[H]
  \centering
  \caption{Climate limits (day: $d_1 \ge 10$\,W\,m$^{-2}$).}
  \label{tab:limits}
  \setlength{\tabcolsep}{4pt}
  \begin{tabular}{@{}lcc@{}}
    \hline
    Output & Day & Night \\
    \hline
    CO$_2$, $y_2$ [ppm]           & $[800,\,1600]$ & $[0,\,1600]$ \\
    Temperature, $y_3$ [$^\circ$C] & $[15,\,20]$   & $[10,\,15]$ \\
    Rel.\ humidity, $y_4$ [\%]     & $[50,\,75]$   & $[50,\,75]$ \\
    \hline
  \end{tabular}
\end{table}

\emph{Actuator limits.} The inputs are bounded by actuator capacity and slew rate,
\begin{equation}
  \underline{u}_k \le u_k \le \overline{u}_k, \qquad |u_k - u_{k-1}| \le 0.1\,u_{\max},
  \label{eq:input_constraints}
\end{equation}
with $\underline{u}_k = 0$ and $\overline{u}_k = u_{\max}$ (Table~\ref{tab:variables}). The
CO$_2$ supply $u_1$ has extra rules. At night it must be zero, and the valve may close
within one period regardless of the rate limit, because photosynthesis has stopped. By day it
must be at least $0.1$\,mg\,m$^{-2}$\,s$^{-1}$, unless the measured CO$_2$ already exceeds
1500\,ppm, in which case the cap takes priority.

\section{Neural ODE Surrogate}
\label{sec:node}

\subsection{Neural ODE formulation}
\label{subsec:node_formulation}

The surrogate replaces the unknown vector field $f$ in~\eqref{eq:plant} with a neural
network $f_\theta$:
\begin{equation}
  \dot{x} = f_\theta(x,u,d) = \sigma_{\dot x} \odot g_\theta(\tilde{x},\tilde{u},\tilde{d}) + \mu_{\dot x},
  \label{eq:node}
\end{equation}
where $\tilde{(\cdot)} = ((\cdot)-\mu)/\sigma$ denotes z-score normalization of the
states, control inputs, and disturbances, while $(\mu_{\dot x},\sigma_{\dot x})$
de-normalize the predicted state derivatives. The network
$g_\theta:\mathbb{R}^{11}\to\mathbb{R}^4$ consists of linear input and output layers
with one hidden layer of $32$ $\tanh$ units. It follows the same Neural-ODE surrogate
structure as \cite{boersma2024bayesian}, although the latter employs a Bayesian
network with only four hidden units and Euler integration. The present formulation is
deterministic, wider, and uses a higher-order integration scheme. The smooth $\tanh$
activation makes $f_\theta$ differentiable and therefore inexpensive to differentiate
within an optimization-based controller.

The discrete surrogate $F_\theta$ applies the same discretization as the plant model:
one fourth-order Runge--Kutta (RK4) step of length $T_s$, with zero-order hold on
$(u,d)$ over the interval. The resulting state is then projected onto the physically
admissible state box $\mathcal{X}=[x^{\min},x^{\max}]$:
\begin{equation}
  x_{k+1} = F_\theta(x_k,u_k,d_k)
          = \Pi_{\mathcal{X}}\bigl(\Phi_{T_s}(f_\theta; x_k,u_k,d_k)\bigr),
  \label{eq:node_discrete}
\end{equation}
where $\Phi_{T_s}$ denotes one RK4 integration step and
$\Pi_{\mathcal{X}}(\cdot)$ denotes projection onto $\mathcal{X}$. Training and
prediction therefore use the same discrete map~\eqref{eq:node_discrete}, so the
surrogate is fitted exactly in the form in which it is later used for simulation and
control.

Because $F_\theta$ can be expressed in CasADi, IPOPT receives automatic derivatives
through the neural vector field and the RK4 integrator. The final projection is
nonsmooth at the boundaries of the state box, so the resulting transition derivatives
are piecewise defined there. Consequently, although the neural vector field
$f_\theta$ is smooth, the projected discrete transition map
$F_\theta$ is not globally smooth.

\subsection{Training data and training}
\label{subsec:data}

The training data are simulated with the true plant~\eqref{eq:plant_discrete}: 2000 one-day
trajectories. Each starts from an initial
state drawn uniformly from a box that covers a whole growing period, including late-season
biomass up to $x_1 = 0.2$\,kg\,m$^{-2}$ and cold spells down to $x_3 = 0$\,$^\circ$C, so
that the model does not extrapolate late in a growing period. Inputs are drawn uniformly
within the actuator limits and smoothed with a 1.5\,h moving average. To cover the humid
conditions an economic controller drives the greenhouse into, 30\% of the days use reduced
ventilation and heating ($\le 5\%$ and $\le 50\%$ of $u_{\max}$), which raises the share of
states above 80\% RH from about 2\% to about 19\%. Each trajectory uses a weather window from
the training pool, perturbed by a Brownian bridge with 15\% of each variable's standard
deviation. In 30\,\% of the trajectories the weather is additionally shifted towards colder
conditions (lower outdoor temperature and radiation, with the outdoor relative humidity
preserved), so that the data also cover cold periods. Trajectories that leave $\mathcal{X}$, mostly because the photosynthesis term
becomes numerically singular, are discarded and resampled. The weather on which the
controllers are evaluated (a contiguous block of 52 days) is excluded from the training pool.

The normalizers are fitted on the training states, inputs and weather, and $\sigma_{\dot x}$
on the finite-difference derivatives $(x_{k+1}-x_k)/T_s$. The parameters $\theta$ minimize
the one-step prediction error of~\eqref{eq:node_discrete}, scaled per state so that all
four states contribute on the same scale:
\begin{equation}
  \mathcal{L}(\theta) = \frac{1}{|\mathcal{D}|}\sum_{\mathcal{D}}
  \Bigl\| \bigl(F_\theta(x_k,u_k,d_k) - x_{k+1}\bigr) \oslash \bigl(T_s\,\sigma_{\dot x}\bigr) \Bigr\|_2^2 ,
  \label{eq:loss}
\end{equation}
where $\mathcal{D}$ is the set of training transitions $(x_k,u_k,d_k,x_{k+1})$ and $\oslash$
is element-wise division. Gradients are backpropagated through the four RK4 stages. We use
AdamW (learning rate $3\times10^{-4}$, weight decay $10^{-5}$) with a cosine learning-rate
schedule, mini-batches of 256, gradient-norm clipping at 1, and 500 epochs.

\subsection{Prediction accuracy}
\label{subsec:accuracy}

The controller relies on $F_\theta$ over the whole horizon, not only one step ahead, so
the model is evaluated on the held-out weather both one step ahead, along a clean 40-day
test trajectory, and in open loop,
\begin{equation}
  \hat{x}_{k+i} = F_\theta\bigl(\hat{x}_{k+i-1}, u_{k+i-1}, d_{k+i-1}\bigr),
\end{equation}
from the true initial state, over ten 2-day test trajectories. Errors are reported per output because the constraints are stated on the outputs. One step ahead, the RMSE is $10.6$\,ppm CO$_2$, $0.030\,^\circ$C and $0.48\,\%$ RH; after 6\,h of open-loop prediction,
the length of the NMPC horizon, it rises to $34.3$\,ppm CO$_2$, $0.12\,^\circ$C and $0.89\,\%$ RH. Relative to its constraint band, humidity is the output predicted least accurately.
To assess the sensitivity to the training data, ten-fold cross-validation was performed by trajectory, with the normalization statistics refitted on each training subset. Pooled over the folds, the validation loss was $1.05$ times the training loss, indicating no systematic overfitting. The fold-wise ratio ranged from $0.24$ to $2.14$, because the one-step loss is
dominated by a few extreme trajectories (for a representative fold model, $1\,\%$ of the trajectories account for $81\,\%$ of the loss), so it depends on which fold contains them. On the held-out weather, the fold models reached 6-h open-loop RMSEs of $22 \pm 6$\,ppm CO$_2$, $0.06 \pm 0.02\,^\circ$C and $0.62 \pm 0.14\,\%$ RH. The model used in the NMPC lies at the less accurate end of this range, so the closed-loop results below are, if anything, conservative with respect to the variability of the training.

\section{Latent Neural ODE Weather Forecaster}
\label{sec:weather}

The perfect forecast assumes knowledge of the future weather that a real controller would
not have. We therefore also learn a forecaster that predicts $d_{k+1},\dots,d_{k+H}$ from
recent measurements. Weather is not Markov in $d$ alone, because the coming hours depend on
the current trend and on the time of day, so the ODE is integrated in a latent space. A GRU
encoder (64 units) reads the last 24 steps of normalized weather together with the
time-of-day features $\tau_k = [\sin(2\pi k/96),\ \cos(2\pi k/96)]$ and returns a latent
initial state $z_0 \in \mathbb{R}^{32}$. The latent state evolves as $\dot{z} = g_\psi(z,\tau)$,
an MLP with two $\tanh$ layers of 64 units, integrated with one RK4 step per period. A
linear decoder gives the forecast as a learned deviation from the last measurement,
\begin{equation}
  \hat{d}_{k+j} = d_k + C z_j, \qquad j = 1,\dots,H,
  \label{eq:weather_decoder}
\end{equation}
so the model starts from the persistence forecast; radiation is clipped at zero. Training
minimizes the mean squared error of the normalized forecast with AdamW (learning rate
$10^{-3}$, weight decay $10^{-4}$, cosine schedule, 120 epochs), with the last 15\% of the
training pool held out for validation and model selection. On the held-out weather with
$H = 24$, the forecaster reduces the mean RMSE relative to persistence by 24\% for
radiation (73.8 vs.\ 97.5\,W\,m$^{-2}$), 21\% for temperature (0.97 vs.\ 1.24\,$^\circ$C)
and 19\% for outdoor CO$_2$; humidity forecasts are no better than persistence.

\section{Closed-Loop Tuning of the Constraint Back-offs (NeuralODE-Hunt)}
\label{sec:hunt}

To compensate for the error of $F_\theta$, the NMPC plans with tightened limits
\begin{equation}
  y^{\min}_{j,k} + o^{\mathrm{lb}}_j \Delta_{j,k} \le y_{j,k} \le
  y^{\max}_{j,k} - o^{\mathrm{ub}}_j \Delta_{j,k}, \qquad j \in \{2, 3, 4\},
  \label{eq:backoff}
\end{equation}
where $\Delta_{j,k} = y^{\max}_{j,k} - y^{\min}_{j,k}$ is the width of the band and the
back-offs $o \in (0, 0.5)^6$ are fractions of it. The limits \eqref{eq:backoff} remain soft,
through the slack variables of Section~\ref{subsec:objective}, and every controller is
still evaluated against the original limits.

Following \cite{cummins2024deepc}, $o$ is tuned offline for closed-loop performance
(NeuralODE-Hunt). At each step, $F_\theta$ is linearized along the previous plan, which turns
\eqref{eq:ocp} into a QP solved with CvxpyLayers \cite{agrawal2019differentiable}; its
solution is differentiable with respect to $o$. Closed-loop episodes of 12\,h, starting
from training states and weather, are simulated not on the evaluation plant but on a Van
Henten model whose dynamics parameters are perturbed by up to $\pm 20\,\%$, and the gradient
of their mean stage cost \eqref{eq:stage_cost} with respect to $o$ is used to update the
back-offs with Rprop (80 epochs, 8 episodes each). The back-offs with the lowest validation
loss are then used unchanged in the full NMPC \eqref{eq:ocp}. 
For a fair comparison, the same procedure is also applied to the exact-model NMPC: its back-offs are tuned with the exact Van Henten model in place of $F_\theta$, on the same perturbed greenhouse and with the same settings.
\section{Economic Profit Indicator}
\label{sec:epi}
To evaluate economic performance, we adopt the economic profit indicator (EPI)
proposed by~\cite{morcego2023reinforcement}, computed over each 40-day evaluation period as
\begin{equation}
  \mathrm{EPI} =
  \underbrace{c_{\mathrm{pri1}} + c_{\mathrm{pri2}}\,x_1(t_f)}_{\text{crop revenue}}
  -
  \underbrace{\sum_{k=0}^{k_f-1}
  \bigl( c_q\,u_{3,k} + 10^{-6}\,c_{\mathrm{co2}}\,u_{1,k} \bigr) T_s}_{\text{heating and CO$_2$ cost}},
  \label{eq:epi}
\end{equation}
where $x_1(t_f)$ is the final dry weight (kg\,m$^{-2}$) at the harvest time $t_f = k_f T_s$,
$u_3$ is the heating power and $u_1$ the CO$_2$ supply rate (Table~\ref{tab:variables}),
$c_{\mathrm{pri1}} = 1.8$\,Hfl\,m$^{-2}$ is the fixed base crop price,
$c_{\mathrm{pri2}} = 16$\,Hfl\,kg$^{-1}$ is the yield-dependent price coefficient,
$c_q = 6.35\times10^{-9}$\,Hfl\,J$^{-1}$ is the heating-energy cost coefficient, and
$c_{\mathrm{co2}} = 0.42$\,Hfl\,kg$^{-1}$ is the CO$_2$ cost coefficient; the factor
$10^{-6}$ converts $u_1$ from mg to kg. The first term is the crop revenue and the second
the cumulative heating and CO$_2$ cost. A positive EPI indicates that the value of the
harvested crop exceeds these operating costs over the growing period.

\section{Experimental Setup}
\label{sec:setup}
Each controller is simulated in closed loop on~\eqref{eq:plant_discrete} over a 40-day growing period, on the held-out weather, and scored on the true plant with
\eqref{eq:stage_cost}. Four periods start on days 3, 6, 9 and 12 of the 52-day held-out block, so they overlap; each is run with the three weather forecasts of
Section~\ref{subsec:objective}. Robustness is assessed with measurement noise: the
controller receives $x_k + \eta_k$, clipped to $\mathcal{X}$, with $\eta_k \sim \mathcal{N}\bigl(0, \operatorname{diag}(\lambda\sigma_{\mathrm{s}})^2\bigr)$ and $\lambda \in \{0.5, 1, 2, 4, 8\}$, while the greenhouse evolves with the true state; for a given period, forecast and $\lambda$, all controllers receive the same noise sequence (one realisation each). The weather measurement is not perturbed. The baseline standard deviations $\sigma_{\mathrm{s}} = [\sigma_W, \sigma_c, \sigma_T, \sigma_h]$, also used for the noisy observations in the training data, represent the short-term measurement uncertainty of the sensed states: $\sigma_W = 5\times10^{-4}$\,kg\,m$^{-2}$ ($0.5$\,g\,m$^{-2}$) for dry weight, $\sigma_c = 10^{-5}$\,kg\,m$^{-3}$ ($\approx 5.5$\,ppm) for CO$_2$, $\sigma_T = 0.1\,^\circ$C for temperature, and $\sigma_h = 5\times10^{-5}$\,kg\,m$^{-3}$ ($\approx 0.3$--$0.4$\,\% RH) for humidity. The temperature and humidity values are consistent with the resolution of greenhouse climate sensors reported in~\cite{albuja2025microclimate}, whereas the CO$_2$ value is treated as residual noise after calibration and filtering. The dry-weight value lies below the filtered errors of 0.25--0.65\,g reported in~\cite{munser2025precise} for a tray-level biomass sensor on 0.24\,m$^{2}$ hydroponic lettuce trays (about 1.0--2.7\,g\,m$^{-2}$), which are covered by $\lambda = 2$--$4$. Since these nominal values are smaller than the spatial and temporal heterogeneity observed in low-tech greenhouses, larger values of $\lambda$ serve as a proxy for larger sensing errors.
We report means over the four periods, with standard deviations for the weighted objective and the EPI: (i) the weighted objective $\sum_k \ell_k$ and its violation part, per climate variable; (ii) the share of sampling steps with a limit violation; (iii) the economic profit indicator (EPI) of Section~\ref{sec:epi}; and (iv) the mean solve time per step.

\section{Results and Discussion}
\label{sec:results}
\begin{figure}[!htbp]
  \centering
  \includegraphics[width=0.7\columnwidth]{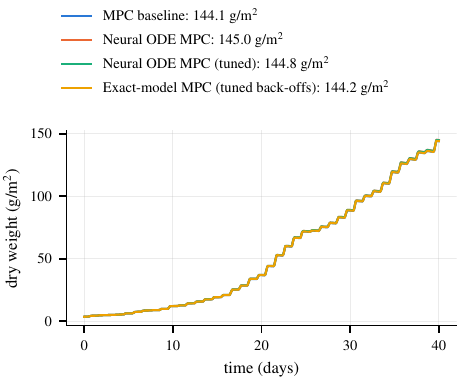}
  \caption{Crop dry weight over the 40-day growing period under the controllers (perfect forecast, start day 3, no noise); the legend gives the final dry weight of each controller.}
  \label{fig:drymatter}
\end{figure}
\begin{figure*}[!htbp]
  \centering
  \includegraphics[width=\textwidth]{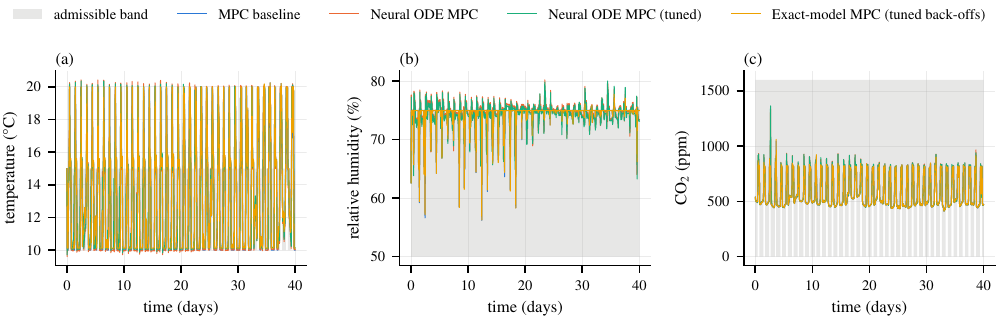}
  \caption{Microclimate under the four controllers (perfect forecast, start day 3, no noise). Grey: admissible band.}
  \label{fig:climate}
\end{figure*}

\begin{figure*}[!htbp]
  \centering
  \includegraphics[width=0.8\textwidth]{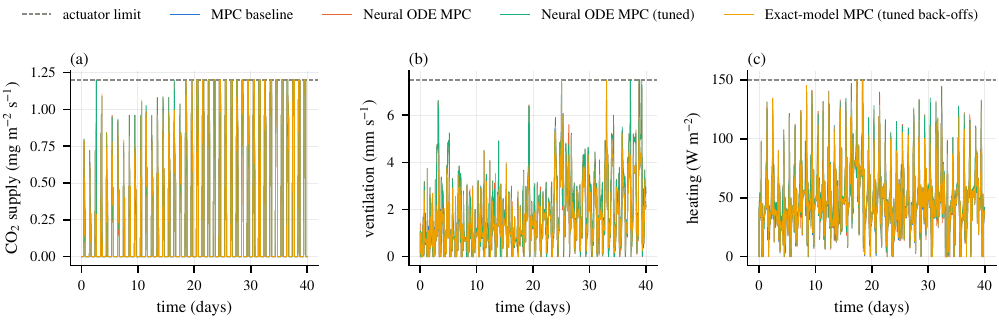}
  \caption{Control inputs under the controllers (perfect forecast, start day 3, no noise):
  (a) CO$_2$ supply $u_1$, (b) ventilation $u_2$ and (c) heating $u_3$. Dashed: actuator
  capacity $u_{\max}$.}
  \label{fig:inputs}
\end{figure*}
\begin{figure*}[!htbp]
  \centering
  \includegraphics[width=0.75\textwidth]{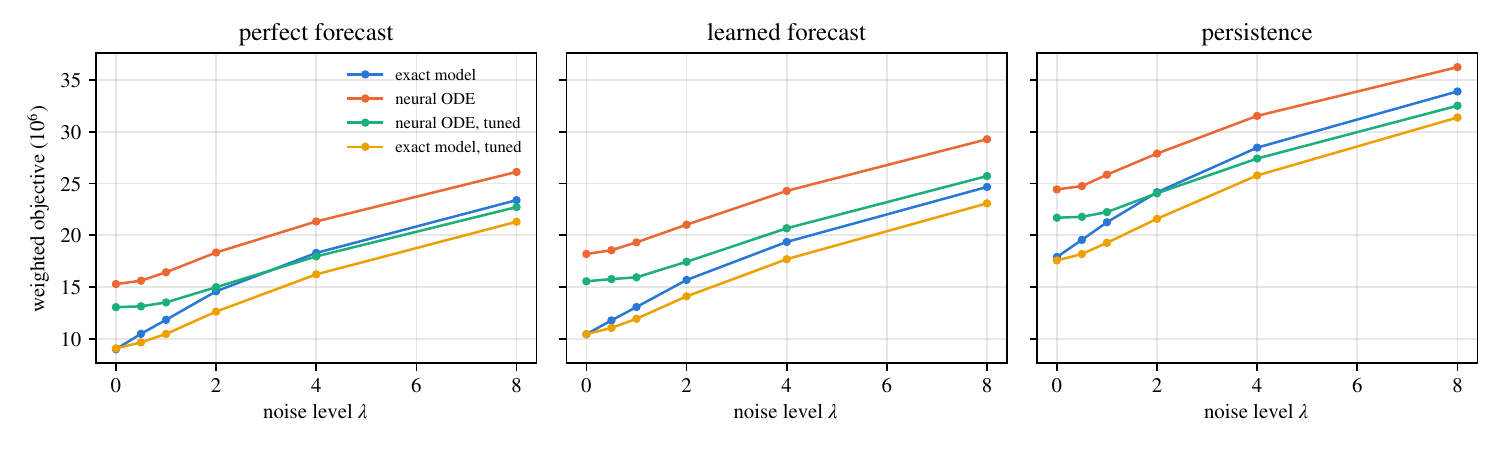}
  \caption{Total closed-loop cost (mean over the four periods) against the
  measurement-noise level $\lambda$, for each weather forecast.}
  \label{fig:noise}
\end{figure*}

\begin{table*}[!htbp]
  \centering
  \small
  \caption{Noise-free closed-loop results, mean over the four 40-day periods (costs in
  $10^6$; $\pm$: standard deviation over the periods).}
  \label{tab:results}
  \setlength{\tabcolsep}{4pt}
  \begin{tabular}{@{}llccccc@{}}
    \hline
    Forecast & Controller & Total cost & Steps viol.\ [\%] & T viol. [$^\circ$C ] & RH viol. [ \%] & EPI [Hfl\,m$^{-2}$] \\
    \hline
    perfect     & exact model       & $9.00 \pm 0.67$  & $14.7$ & $0.08$ & $0.09$ & $3.08 \pm 0.27$ \\
                & exact model, tuned & $9.08 \pm 0.68$ & $12.8$ & $0.08$ & $0.12$ & $3.06 \pm 0.27$ \\
                & neural ODE        & $15.29 \pm 0.55$ & $65.2$ & $0.93$ & $5.53$ & $3.09 \pm 0.27$ \\
                & neural ODE, tuned & $13.06 \pm 0.57$ & $41.6$ & $0.18$ & $3.72$ & $3.06 \pm 0.27$ \\
    \hline
    learned     & exact model       & $10.45 \pm 0.69$ & $16.9$ & $0.95$ & $0.09$ & $2.97 \pm 0.27$ \\
                & exact model, tuned & $10.45 \pm 0.68$ & $14.3$ & $0.88$ & $0.12$ & $2.95 \pm 0.27$ \\
                & neural ODE        & $18.20 \pm 0.35$ & $66.7$ & $3.05$ & $6.14$ & $3.00 \pm 0.28$ \\
                & neural ODE, tuned & $15.56 \pm 0.41$ & $47.4$ & $2.05$ & $4.05$ & $2.97 \pm 0.28$ \\
    \hline
    persistence & exact model       & $17.90 \pm 0.85$ & $15.4$ & $8.15$ & $0.10$ & $3.13 \pm 0.27$ \\
                & exact model, tuned & $17.58 \pm 0.84$ & $14.1$ & $7.76$ & $0.13$ & $3.11 \pm 0.27$ \\
                & neural ODE        & $24.44 \pm 0.80$ & $71.1$ & $9.45$ & $5.43$ & $3.13 \pm 0.27$ \\
                & neural ODE, tuned & $21.70 \pm 0.77$ & $43.5$ & $8.13$ & $3.80$ & $3.10 \pm 0.27$ \\
    \hline
  \end{tabular}
\end{table*}

\begin{table*}[!htbp]
  \centering
  \small
  \caption{Total weighted objective ($10^6$, mean over the four periods) under measurement noise of $\lambda$ times the sensor noise ($\lambda = 0$: noise-free). Exact+bo and NODE+bo denote the exact-model and neural-ODE NMPC, each with back-offs tuned for that controller by NeuralODE-Hunt.}
  \label{tab:noise}
  \scriptsize
  \setlength{\tabcolsep}{2.5pt}
  \setlength{\tabcolsep}{4pt}
  \begin{tabular}{@{}c cccc c cccc c cccc@{}}
    \hline
     & \multicolumn{4}{c}{perfect forecast} & & \multicolumn{4}{c}{learned forecast} & & \multicolumn{4}{c}{persistence forecast} \\
    \cline{2-5} \cline{7-10} \cline{12-15}
    $\lambda$ & exact & exact+bo & NODE & NODE+bo & & exact & exact+bo & NODE & NODE+bo & & exact & exact+bo & NODE & NODE+bo \\
    \hline
    0   &  9.00 &  9.08 & 15.29 & 13.06 & & 10.45 & 10.45 & 18.20 & 15.56 & & 17.90 & 17.58 & 24.44 & 21.70 \\
    0.5 & 10.49 &  9.66 & 15.62 & 13.14 & & 11.78 & 11.06 & 18.56 & 15.77 & & 19.56 & 18.20 & 24.76 & 21.79 \\
    1   & 11.84 & 10.47 & 16.43 & 13.52 & & 13.08 & 11.94 & 19.32 & 15.94 & & 21.26 & 19.28 & 25.86 & 22.25 \\
    2   & 14.59 & 12.63 & 18.34 & 14.99 & & 15.69 & 14.10 & 21.03 & 17.44 & & 24.16 & 21.59 & 27.90 & 24.06 \\
    4   & 18.30 & 16.23 & 21.34 & 17.96 & & 19.36 & 17.69 & 24.29 & 20.68 & & 28.47 & 25.79 & 31.54 & 27.42 \\
    8   & 23.40 & 21.31 & 26.12 & 22.73 & & 24.67 & 23.09 & 29.28 & 25.72 & & 33.90 & 31.38 & 36.24 & 32.52 \\
    \hline
  \end{tabular}
\end{table*}

Table~\ref{tab:results} summarizes the noise-free results and Table~\ref{tab:noise} the
results under measurement noise. Differences between controllers are compared within each
growing period, since the weather makes the absolute values vary from period to period.
Here, total cost is the weighted MPC objective, including climate-violation penalties,
not a monetary operating cost. The separate EPI measures economic return. The objective
includes a CO$_2$ lower-limit violation contribution of roughly $8.5$--$9\times10^6$ for
all controllers, because the daytime 800\,ppm limit cannot be met at every sunrise.

\emph{Model mismatch.} The controllers grow almost the same crop (Fig.~\ref{fig:drymatter}); they differ mainly in how they use the actuators (Fig.~\ref{fig:inputs}) and, as a result, in how well they maintain humidity within its band (Fig.~\ref{fig:climate}). Without noise, the neural ODE-based NMPC reaches the same economic
return as the exact-model NMPC (EPI within $0.03$\,Hfl\,m$^{-2}$ for every forecast), but its
closed-loop cost is 37--74\,\% higher. With the perfect forecast, 86\,\% of this difference
comes from humidity violations (Fig.~\ref{fig:climate}), consistent with humidity being the
output the surrogate predicts least accurately (Section~\ref{subsec:accuracy}).
\begin{table}[!t]
  \centering
  \caption{Tuned constraint back-offs (\% of the band width $\Delta_{j,k}$), from an initial value of 1\,\%.}
  \label{tab:backoffs}
  \setlength{\tabcolsep}{4pt}
  \begin{tabular}{@{}lcccc@{}}
    \hline
    & \multicolumn{2}{c}{neural ODE} & \multicolumn{2}{c}{exact model} \\
    Output & $o^{\mathrm{lb}}_j$ & $o^{\mathrm{ub}}_j$ & $o^{\mathrm{lb}}_j$ & $o^{\mathrm{ub}}_j$ \\
    \hline
    CO$_2$, $y_2$         & 0.15 & 0.98 & 0.89 & 0.76 \\
    Temperature, $y_3$    & 2.19 & 1.51 & 2.61 & 0.00 \\
    Rel. humidity, $y_4$  & 1.18 & 1.16 & 2.26 & 0.17 \\
    \hline
  \end{tabular}
\end{table}

\emph{Back-off tuning.} Starting from the nominal limits ($o = 0$) of the untuned controllers, the tuned back-offs (Table~\ref{tab:backoffs}) remained small: by day, they tightened the temperature band by at most 0.13\,$^\circ$C and the humidity band by at most 0.6\,\% RH. For the exact model, the tuning moves the plan away from the lower temperature and humidity limits and leaves the upper limits almost untouched, whereas for the neural ODE it tightens both sides of the temperature and humidity bands by similar amounts. These small margins lowered the noise-free weighted objective of the neural-ODE NMPC by 11--15\,\% and the share of violating steps from 65--71\,\% to 42--47\,\%, mainly by reducing temperature and humidity violations, with an EPI at most $0.03$\,Hfl\,m$^{-2}$ lower. For the exact-model NMPC, the tuned back-offs have little effect on the noise-free weighted objective (from 9.00 to 9.08 with the perfect forecast, 10.45 unchanged with the learned forecast, and from 17.90 to 17.58 with persistence), while slightly reducing the share of violating steps. Even against this tuned exact-model comparator, the tuned neural-ODE NMPC has a 23--49\,\% higher noise-free objective.

\emph{Weather forecast.} For every controller, the cost increases from the perfect forecast
to the learned forecast to persistence. The learned forecast recovers 84\,\% (exact model),
68\,\% (neural ODE) and 71\,\% (tuned neural ODE) of the cost increase caused by
persistence, mostly through fewer temperature violations, consistent with persistence
planning with the wrong day/night temperature band when it predicts night for the whole
horizon.

\emph{Measurement noise.} Noise increases the weighted objective of every controller
(Table~\ref{tab:noise}, Fig.~\ref{fig:noise}), but by very different amounts. At the noise level of the training data ($\lambda = 1$), the objective rises, relative to each controller's own noise-free value, by 19--32\,\% for the nominal exact-model NMPC, 10--15\,\% for the exact-model NMPC with its tuned back-offs, 6--7\,\% for the untuned and 2--4\,\% for the tuned neural-ODE NMPC. The back-offs thus reduce the noise sensitivity of both models, and the tuned neural-ODE NMPC degrades least. This smaller degradation does not, however, offset its higher noise-free objective: with tuned back-offs, the exact-model NMPC remains better at every forecast and noise level, although the gap narrows from 23--49\,\% without noise to 4--11\,\% at $\lambda = 8$ (e.g.\ $21.31$ vs.\ $22.73\times10^6$ with the perfect forecast). The EPI changes by less than $0.1$\,Hfl\,m$^{-2}$ across noise levels, so the increase reflects constraint penalties rather than crop return. A controller whose performance degrades slowly with measurement error is of particular interest where sensing is less accurate and the climate more variable, as in low-tech Chinese solar greenhouses with their large temperature fluctuations~\cite{Sun2015}; testing the controllers under such conditions is left to future work.

\emph{Computation.} The mean solve time per step is 0.93--1.09\,s with the neural ODE and 0.21--0.30\,s with the Van Henten model, about 3.5--5 times longer but far below the 900\,s sampling period. For this compact four-state model, the surrogate does not reduce online computation; whether it does for more detailed source models remains open.

\emph{Limitations.} This study is based on simulation with a known plant model,
a single trained neural-ODE surrogate, and four staggered 40-day weather
periods. Each noise level is evaluated using one noise realisation per period,
so the reported results do not capture variability across stochastic
 realisations. Moreover, only the state measurements are assumed noisy; errors
in the measured weather inputs are not considered. Finally, the back-offs of
both controllers were tuned by the same linearised procedure on a single
perturbed greenhouse, so other tuning settings could give different margins.
\section{Conclusion}
\label{sec:conclusion}
A neural ODE learned from simulated data achieved an EPI similar to that of exact-model NMPC, but a higher weighted objective, largely because of humidity violations. Offline back-off tuning reduced the neural-ODE objective by 11--15\,\%, and the same procedure also reduced the noise sensitivity of the exact-model controller. Under measurement noise, the tuned neural-ODE NMPC degraded least, but the exact-model NMPC with its own tuned back-offs kept the lower absolute objective in every tested forecast and noise condition. The latent neural ODE forecaster recovered 68--84\,\% of the objective increase caused by persistence forecasting. These findings are limited to a known simulated plant, one trained surrogate and four staggered weather periods. Future work will move the approach towards practical deployment: learning the surrogate from operational measurements of a real greenhouse instead of simulated data, estimating the states that are not measured online, such as crop dry weight, from the available climate sensors, accounting for errors in the measured weather inputs, and tuning the back-offs from logged closed-loop data. The controller will then be tested in a physical greenhouse, starting with low-tech greenhouses such as Chinese solar greenhouses, where large climate fluctuations and less accurate sensing make a slow degradation under measurement error particularly valuable.

\section*{Acknowledgments}
This research was funded by the Engineering and Physical Sciences Research Council (EPSRC) and the AgriFoRwArdS Centre for Doctoral Training (CDT) under grant number EP/S023917/1.
The authors used Claude (Anthropic) to assist with drafting and language editing throughout the paper. All content produced with this tool was reviewed, edited and verified by the authors, who take full responsibility for the content of the paper, including its methods, results and conclusions.
\printbibliography
\end{document}